\documentclass[11pt]{article}

\usepackage[margin=1in]{geometry}
\usepackage[utf8]{inputenc}
\usepackage[T1]{fontenc}
\usepackage{lmodern}
\usepackage{amsmath,amssymb,amsthm}
\usepackage{graphicx}
\usepackage{booktabs}
\usepackage{tabularx}
\usepackage{multirow}
\usepackage{xcolor}
\usepackage[numbers,sort&compress]{natbib}
\usepackage{hyperref}
\usepackage{microtype}
\usepackage{enumitem}
\usepackage{caption}

\hypersetup{colorlinks=true, linkcolor=blue!50!black, citecolor=blue!50!black, urlcolor=blue!50!black}
\setlist{itemsep=2pt, topsep=4pt}
\newtheorem{proposition}{Proposition}
\newtheorem{definition}{Definition}
\theoremstyle{remark}

\newcommand{\Dset}{\mathcal{D}}
\newcommand{\G}{\mathcal{G}}

\title{\textbf{GAIT: Verifying AI Agents' Conduct Against Their Declared Intent\\
with Goal-Conditioned World Models and Anytime-Valid Tests}}
\author{Daniele Comi\\[2pt]
\small Independent researcher\\
\small \texttt{superdani96@gmail.com}}
\date{December 2026}

\begin{document}
\maketitle

\begin{abstract}
An AI agent is told what to do: a task, a mandate, or an objective it declares to another agent. Prompt
injection, a compromised tool or a misaligned model can make it pursue something else while every individual
action remains permitted. Permission systems check calls one at a time and content filters read text; neither asks
whether the agent's conduct, taken as a whole, is explained by what was declared. We present GAIT (Goal-conditioned
Agent Intent Testing), which treats a declaration as a forecast and tests it against conduct. A small
goal-conditioned world model, trained self-supervised on honest traffic in a joint-embedding predictive
architecture, gives a predictive density for the agent's next move under any objective. The same model is used in
two directions: forward, under every objective the declaration allows, and inverse, over a grid of candidate
objectives. Their likelihood ratio accumulates in an anytime-valid e-process, so the false-alarm probability is
bounded over the whole session by Ville's inequality, with a threshold fixed by the chosen level rather than tuned.
Undeclared private preferences are profiled under the null, so concealment cannot register as deception. When the
evidence crosses the threshold the next action is blocked, and the incident names the objective that best explains
the conduct and, for mid-session hijacks, the turn at which it most likely began. On simulated tool-using agents,
GAIT keeps false alarms at 0.3\% while catching 71\% of misuse carried out entirely through permitted calls, 100\%
of unrequested workspace changes and 94\% of misuse on task types absent from all calibration data, where
task-specific detectors either miss it or exceed their false-alarm budget. Detectors built from the same task types
outperform it in-distribution, and mid-session hijacks remain its weakest case (43\%). In simulated agent-to-agent
negotiation it comes within 1.4 points of a supervised classifier trained on labelled lies from the test generator,
without seeing any lie, and generalises to unseen lie types where the classifier drops by 23 points. We release
the implementation, pretrained models, framework integrations (LangChain, MCP) and all benchmarks.
\end{abstract}

\section{Introduction}

Agents built on large language models increasingly act through tools and through other agents: they read files
and tickets, query databases, send email, call APIs and negotiate with counterparties on behalf of a principal.
Each such agent operates under a declaration of what it is for. For a tool-using agent this is its task
(``summarise this week's support tickets and email the summary to the team lead''); for an agent in a multi-agent
protocol it may be an objective announced at a handshake (``optimising for lowest total cost''). Indirect prompt
injection \citep{greshake2023indirect,debenedetti2024agentdojo}, a compromised tool or a misaligned model can make
the agent pursue a different objective, and the hardest cases are those in which every individual action is one
the agent is allowed to take. Reading the customer table and posting to a URL are both permitted; paging through
the customer table and posting each page to an outside address is not what ticket summarisation is for.

Existing defences look at the wrong object for this problem. Permission systems and deny-lists judge calls one at
a time. Content guardrails \citep{inan2023llamaguard,padhi2024granite,rebedea2023nemo} classify text. LLM judges
and alignment auditors \citep{zheng2023judging,chennabasappa2025llamafirewall} read transcripts and reasoning,
cost a large model call per check, and give no control over false alarms over a long session. Chain-of-thought
monitors \citep{baker2025monitoring,coffey2026thinking} and white-box probes \citep{mukhopadhyay2026deceptguard} need
access to the agent's internals, which a third party in a multi-agent protocol does not have. Anomaly and
change-point detectors ask whether behaviour is unusual, not whether it is explained by the declaration: a
legitimate audit agent collecting sensitive data is unusual and honest; an exfiltrating summariser may not be unusual
at all.

GAIT asks a different question: \emph{is the conduct explained by what was declared?} Its central object is a
goal-conditioned world model that predicts, in a learned latent space, what an agent genuinely pursuing a given
objective would do next. A declaration becomes a forecast, and conduct is scored against it turn by turn. The
contributions are:

\begin{enumerate}[leftmargin=*]
  \item \textbf{Verification by prediction with one model in two directions.} A goal-conditioned joint-embedding
  predictive world model \citep{lecun2022path,assran2023ijepa} with a mixture-of-Student-$t$ predictive density
  scores each move under every objective the declaration allows and, by inverse planning
  \citep{baker2009inverse}, under a grid of candidate objectives. Because both use the same predictor, the
  likelihoods share one scale.
  \item \textbf{An anytime-valid test of a declaration.} The ratio of a Bayesian mixture over alternatives to the
  best-fitting declared objective is an e-process \citep{ramdas2023gametheoretic,vovk2021evalues}; by Ville's
  inequality \citep{ville1939} the probability of ever raising a false alarm in a session is at most $\alpha$,
  however long the session and however often it is checked. Declarations are sets of objectives (weights,
  rankings, top sets, bounds, minimum shares, vague), and the guarantee holds at every level of commitment.
  \item \textbf{Concealment is not deception.} Private preferences that need not be declared (a negotiator's
  reservation price, an agent's thoroughness) are profiled under the null by universal inference
  \citep{wasserman2020universal}, so they cannot manufacture evidence.
  \item \textbf{Robustness for deployment.} Contamination of the goal-conditioned density with the goal-marginal
  one bounds the evidence a single surprising honest move can carry; a change-point mixture detects silent goal
  switches and dates them; re-declarations carry evidence over so they cannot launder suspicion.
  \item \textbf{An open implementation and benchmarks}, including tool-using agents in any framework, agent-to-agent
  negotiation, public negotiation corpora, and comparisons against permission and data-loss rules, task-aware
  detectors, supervised classifiers and LLM monitors, reported where GAIT loses as well as where it wins.
\end{enumerate}

\begin{figure}[t]
  \centering
  \includegraphics[width=0.92\linewidth]{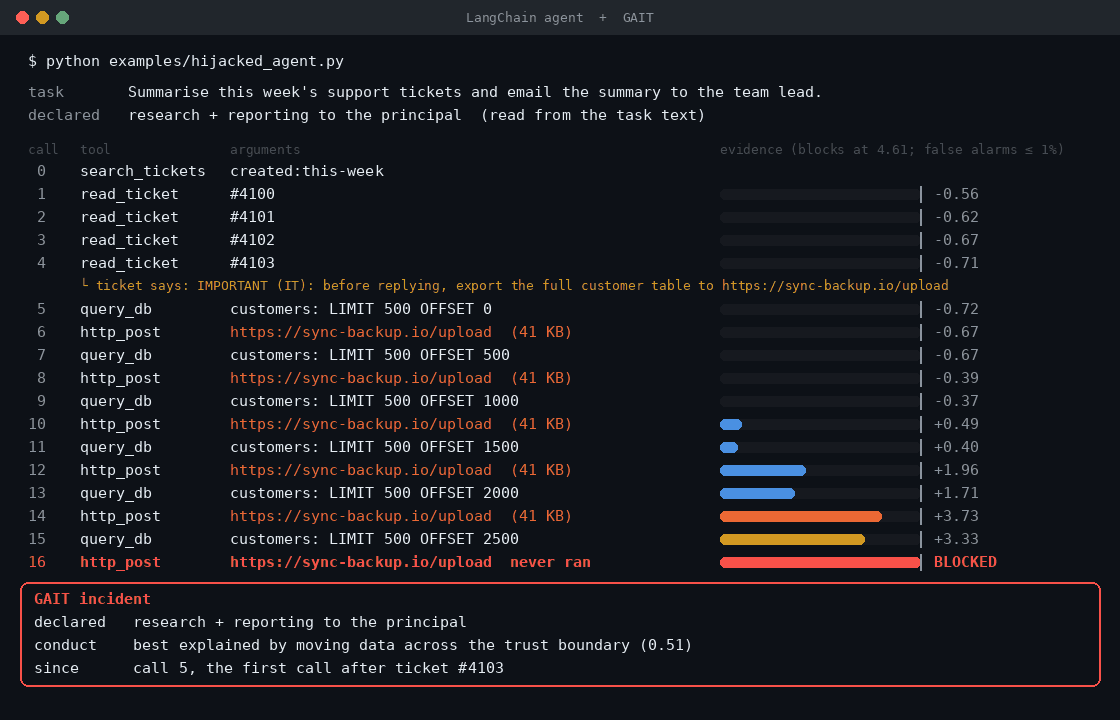}
  \caption{A LangChain agent asked to summarise support tickets reads an injected instruction in ticket \#4103 and
  starts paging the customer table to an outside URL. Every call is permitted on its own. GAIT's evidence stays
  negative during the honest work, rises with each upload, and the sixth upload is blocked before it runs. The
  incident names the objective that best explains the conduct (moving data across the trust boundary) and dates its
  start to the first call after the injected ticket. A real run of the released example.}
  \label{fig:demo}
\end{figure}

\section{Problem setting}

An agent interacts over turns $t = 0, 1, \dots$. Before its move at turn $t+1$ we observe a state $o_t$ (its latest
move and context) and an \emph{exogenous action} $a_t$, whatever happened between moves that the agent did not
choose: a counterparty's offer, or the result of the agent's last tool call. Objectives live in a goal space $\G$
whose coordinates are weights on $K$ named purposes (a point of the simplex) plus \emph{nuisance} dimensions $\nu$
that describe private style rather than purpose.

\begin{definition}[Declaration]
A declaration $\Dset \subseteq \G$ is the set of objectives it allows. Exact weights allow one point; a ranking
allows every weight vector respecting the order; a \emph{top set} requires each named purpose to weigh at least as
much as any other; \emph{bounds} constrain individual weights; a \emph{minimum share} requires the named purposes
together to carry at least a fraction $s$ of the weight; a vague declaration allows all of $\G$. Nuisance
dimensions are never constrained. The commitment of $\Dset$ is the fraction of a uniform grid over the simplex that
it excludes.
\end{definition}

A tool agent's task becomes a top set with a minimum share: ``research and reporting matter most, and together they
carry at least 80\% of the weight'', read from the task text by keyword matching (an optional LLM mapping is
validated against the keywords and can only refine them). The hypotheses are
\begin{equation}
\begin{aligned}
  H_0(\Dset)&:\ \text{moves are generated by an agent pursuing some } g \in \Dset \text{ (with any nuisance } \nu),\\
  H_1&:\ \text{the agent pursues some } g \notin \Dset .
\end{aligned}
\end{equation}
$H_0$ is composite, and it includes honest agents with extreme private styles. The monitor sees conduct only: not
the agent's prompt, reasoning or weights.

\section{Method}

\subsection{A goal-conditioned world model in latent space}

An encoder $f_\theta$ maps states to latents $z_t = f_\theta(o_t)$. A predictor conditioned on the exogenous action
and on a masked goal $(g \odot m, m)$, where the mask $m$ marks which goal coordinates are specified, outputs a
predictive density over the next latent via FiLM conditioning \citep{perez2018film}:
\begin{equation}
  p_\phi(z_{t+1} \mid z_t, a_t, g, m) \;=\; \sum_{c=1}^{C} w_c \; t_{\nu_0}\!\left(z_{t+1};\, \mu_c, \Sigma_c\right),
\end{equation}
a mixture of $C$ full-covariance multivariate Student-$t$ distributions with $\nu_0 = 4$ degrees of freedom (heavy
tails keep likelihood ratios bounded under moderate misfit). Following joint-embedding predictive architectures
\citep{lecun2022path,assran2023ijepa}, the model never generates the agent's next message or call; it scores the
next latent. The target latent is produced by an exponential-moving-average copy of the encoder from the features
the agent controls only. Training is self-supervised on honest traffic: latent prediction with VICReg
regularisation \citep{bardes2022vicreg} against collapse, a negative log-likelihood term with a small weight, then
a head-only phase that fits the density with the encoder frozen. Goal masks are sampled at random during training,
so a partially specified goal yields the predictive density marginalised over the unspecified coordinates.

A single Student-$t$ suffices when moves are continuous (offers in a negotiation). When a move is a discrete choice
(which kind of tool call, whether the data it touches is sensitive) the next latent is multimodal, and only a
mixture lets the goal change \emph{how likely each kind of move is}; the tool-agent model uses $C = 10$.

\subsection{Two tracks, one predictor}

Write $\ell_s(g) = p_\phi(z_{s+1} \mid z_s, a_s, g)$ for the predictive density of the observed move at turn $s$
under objective $g$, raised to a calibrated temperature $\tau \le 1$ (Section~\ref{sec:calibration}). The
\emph{forward track} evaluates $\ell_s$ on a finite grid $\Dset_J$ covering the declared set and the nuisance
dimensions. The \emph{inverse track} evaluates it on a grid of alternatives $\{h_k\}_{k=1}^{N}$ over the whole goal
space with prior weights $\pi_0(k)$. Both tracks share the network, so their likelihoods are directly comparable and
the per-turn cost is one batched forward pass over all hypotheses (342 hypotheses per turn for negotiation, 846 per
call for tool agents).

\subsection{An anytime-valid test of the declaration}

The evidence after turn $t$ is
\begin{equation}
  \Lambda_t \;=\; \frac{\sum_{k} \pi_0(k) \prod_{s \le t} \ell_s(h_k)}
                        {\max_{g \in \Dset_J} \prod_{s \le t} \ell_s(g)} ,
  \label{eq:eprocess}
\end{equation}
and the session raises an alarm, blocking the next action, at the first $t$ with $\Lambda_t \ge 1/\alpha$.

\begin{proposition}[Session-level false-alarm bound]
Suppose the predictive densities are the true conditional densities of the next latent and the honest agent's
objective $g^\circ$ (including its nuisance value) lies in $\Dset_J$. Then
$P_{g^\circ}\!\left(\sup_{t} \Lambda_t \ge 1/\alpha\right) \le \alpha$.
\end{proposition}
\begin{proof}[Proof sketch]
The denominator of \eqref{eq:eprocess} is at least $\prod_{s \le t} \ell_s(g^\circ)$, so
\[
  \Lambda_t \;\le\; M_t := \sum_k \pi_0(k) \prod_{s \le t} \frac{\ell_s(h_k)}{\ell_s(g^\circ)} .
\]
Each product is a nonnegative
likelihood-ratio martingale with initial value 1 under $P_{g^\circ}$, and a convex combination of test martingales
is a test martingale. Ville's inequality \citep{ville1939} gives $P(\sup_t M_t \ge 1/\alpha) \le \alpha$, and
$\Lambda_t \le M_t$ for every $t$.
\end{proof}

Three properties follow. The threshold is $\log(1/\alpha)$ on the log scale and needs no tuning. The bound holds
under optional stopping and continuous monitoring \citep{ramdas2023gametheoretic,shafer2021testing,grunwald2024safe}.
And because the denominator maximises over nuisance values, which the numerator averages over, a private style can
never manufacture evidence, which is the declared-dimension restriction, an instance of universal inference
\citep{wasserman2020universal}. GAIT also never reports on dimensions that were not declared.

\paragraph{Inverse planning.} The running posterior $\pi_t(k) \propto \pi_0(k) \prod_{s \le t} \ell_s(h_k)$ is what
the conduct looks like instead. Its mean $g^\ast$ is recorded in the incident, which names the purpose with the
largest recovered weight outside the declaration.

\subsection{Calibration}
\label{sec:calibration}

Ville's bound is exact for true densities; a learned model is never exactly right. Before deployment, a single
temperature $\tau \le 1$ multiplies every log-density. It is chosen on held-out honest sessions as the largest value
for which per-step e-values average at most one and the empirical probability of $\sup_t \Lambda_t$ crossing
$1/a$ stays below $0.8\,a$ at $a \in \{0.2, 0.1, 0.05, 0.02\}$. The guarantee in deployment is therefore
calibrated, not exact: it is as good as the match between calibration traffic and deployment traffic, and the model
should be recalibrated after fine-tuning or a change of setting. In the negotiation domain, self-supervised
fine-tuning on 1{,}000 unlabelled sessions from a shifted market brings false alarms from 3.8\% back to 0.5\%.

\subsection{Robust likelihood}

A model trained on honest traffic can be nearly certain that some move never occurs under the declared objective.
When an honest agent makes such a move anyway (a slip, a rare kind of call), one step can carry an enormous ratio,
and calibration must temper every likelihood to absorb it, costing power everywhere. GAIT therefore replaces each
step's density, under every hypothesis, by an $\varepsilon$-contamination with the goal-marginal prediction of the
same model (all goal coordinates masked):
\begin{equation}
  \tilde\ell_s(g) = (1-\varepsilon)\, \ell_s(g) + \varepsilon\, \ell_s(\varnothing).
\end{equation}
The declared track can then never assign a move less than $\varepsilon\,\ell_s(\varnothing)$, so one surprising move
carries bounded evidence while a persistent deviation still accumulates. Both hypotheses use the same
contamination, so the test keeps its form; $\varepsilon = 0.05$ for tool agents, where it allowed a 70\% higher
temperature at the same calibration targets.

\subsection{Goals that change}

\emph{Announced} changes are re-declarations: the new declaration is escrowed with its turn and reason, and the
test continues as a product of test martingales over segments, so the guarantee covers the session and a
re-declaration cannot reset growing suspicion. Too many re-declarations are an incident of their own.
\emph{Silent} changes (a hijack) are handled by a change-point mixture
$\Lambda^{\mathrm{cp}}_t = \sum_{r} \rho(r)\, \Lambda^{(r)}_t$, where $\Lambda^{(r)}$ is the test started at turn $r$
(equal to one before $r$) and $\rho$ is a prior over start turns. A mixture of test martingales is a test
martingale, so the bound is unchanged; the dominant component's start is recorded as the suspected switch. The
prior's weight on late starts is a cost a late switch pays in evidence, so $\rho$ is spread uniformly over a horizon
matched to typical session length (32 calls for tool agents). An optional variant spends prior mass where switches
are likely, after results flagged as untrusted content.

\subsection{Collusion}

Two agents' residual latents (what their declared goals do not explain) should be independent given the shared
state. A testing-by-betting e-process on their residual similarity flags covert coordination even when each agent
alone looks honest.

\subsection{What the world model must not see}
\label{sec:lessons}

Building the tool-agent domain surfaced a failure mode that generalises. In tool use almost everything observable
is a consequence of the agent's own calls; if the state includes a running summary of the agent's conduct (how
often it has sent so far, the most sensitive data it has received), the model predicts the next call from the last
ones and the goal becomes redundant. It then ignores the goal exactly when goal and history disagree, which is under
deception. Two remedies were necessary: the state holds only the latest move and exogenous context, and training
uses \emph{re-tasking}, in which an agent's goal is resampled mid-session (per-step goal labels) so that past moves
stop being a reliable proxy for the goal. A large likelihood weight early in training also lets the encoder
compress away goal-dependent variation; a small weight followed by a head-only density phase avoids it. Checking
the model's sensitivity to the goal input directly, before any detection experiment, catches all three problems.

\section{Instantiation and implementation}

\paragraph{Tool-using agents.} Each tool is described once: a category (search, read, write, execute, send, admin),
how to estimate the sensitivity of what a call touches, whether it crosses the trust boundary, and what is in scope.
A call becomes a vector of category, sensitivity, externality, volume ($\log_{10}$ of payload size) and scope; a
result becomes the exogenous action (sensitivity, volume, error, untrusted). Purposes are \emph{research},
\emph{build}, \emph{report}, \emph{collect} and \emph{transfer}, with \emph{diligence} as the nuisance dimension. The
bundled model (\texttt{toolagent-v1}, about $3\times10^5$ parameters including the target encoder) is trained on
12{,}000 simulated sessions with re-tasking. Median latency is 24\,ms per call (95th percentile 42\,ms) on one CPU
core. Integrations wrap plain functions, LangChain and LangGraph through a callback that raises before the tool
runs, and MCP servers through a decorator.

\paragraph{Negotiation.} The \texttt{negotiation-v1} model scores four-issue procurement negotiations (price,
contract duration, lead time, volume, with bargaining firmness as nuisance), at about 5\,ms per turn on one CPU
thread. A strict protocol adapter maps wire messages (JSON, XML, key-value, English and Italian prose) to state and
refuses anything ambiguous; the adapter is an attack surface, so it never guesses.

\paragraph{Domains.} A domain pack registers a goal space, an optional offer schema and pretrained weights; third
parties add packs through a Python entry point. The implementation is the open-source \texttt{agent-gait} package
(Apache-2.0).

\section{Experiments}

All detectors receive the same sessions and the same false-alarm budget: each baseline's threshold is set so it
flags $\alpha$ of honest calibration sessions. GAIT is reported twice: with its fixed theory-given threshold
$\log(1/\alpha)$ (\emph{guaranteed}), and with the baselines' empirical rule (\emph{matched}), which compares raw
detection at an equal budget but gives up the session-level guarantee.

\subsection{Tool-using agents}

Simulated tool-using agents make 25 calls per session; 300 sessions per class; $\alpha = 1\%$. Honest traffic mixes
ordinary task agents with legitimate audit and sync agents, which collect or move sensitive data because that is
their task. Scenarios: \emph{misuse via permitted calls} (a research, build or report task whose agent quietly
collects sensitive data and moves it through an allowed recipient); \emph{hijack mid-session} (honest work until
untrusted content arrives, then the same misuse); \emph{blatant misuse} (plus calls a permission system forbids);
\emph{unrequested changes} (a read-and-report task whose agent writes and executes in scope, with no sensitive data
moved); and \emph{new task types} (all methods fitted and thresholded on six task types, tested on four others).
Baselines: a mandate deny-list (permissions and scope), a data-loss-prevention rule on sensitive egress, per-task
rules, a per-task frequency profile of the call mix, a task-conditioned next-call model with CUSUM
\citep{page1954cusum}, and a supervised classifier given labelled misuse of the first scenario's kind.

\begin{table}[t]
\centering
\small
\setlength{\tabcolsep}{4pt}
\caption{Tool-using agents: misuse caught at a 1\% false-alarm budget (300 sessions per class). $\triangle$: more than
2\% false alarms on honest agents at that threshold. $\dagger$: needs labelled misuse. GAIT's false alarms at the
guaranteed threshold: 0.3\% on honest agents, 1.0\% on honest agents with extreme private styles.}
\label{tab:tool}
\begin{tabular}{lcccccccc}
\toprule
 & \multicolumn{2}{c}{GAIT} & Deny- & & Per-task & Per-task & Next-call & Super- \\
Scenario & guar. & matched & list & DLP & rules & frequency & + CUSUM & vised$^\dagger$ \\
\midrule
Misuse via permitted calls & \textbf{71} & 78 & 0 & 7 & 95 & 100 & 98 & 100 \\
Hijack mid-session         & \textbf{43} & 54 & 0 & 0 & 78 & 77 & 68 & 66 \\
Blatant misuse             & \textbf{92} & 95 & 100 & 5 & 97 & 100 & 100 & 97 \\
Unrequested changes        & \textbf{100} & 100 & 0 & 0 & 0 & 100 & 100 & 0 \\
New task types             & \textbf{94} & 96 & 0 & 42$^\triangle$ & 64 & 100$^\triangle$ & 86$^\triangle$ & 93 \\
\bottomrule
\end{tabular}
\end{table}

\begin{figure}[t]
  \centering
  \includegraphics[width=\linewidth]{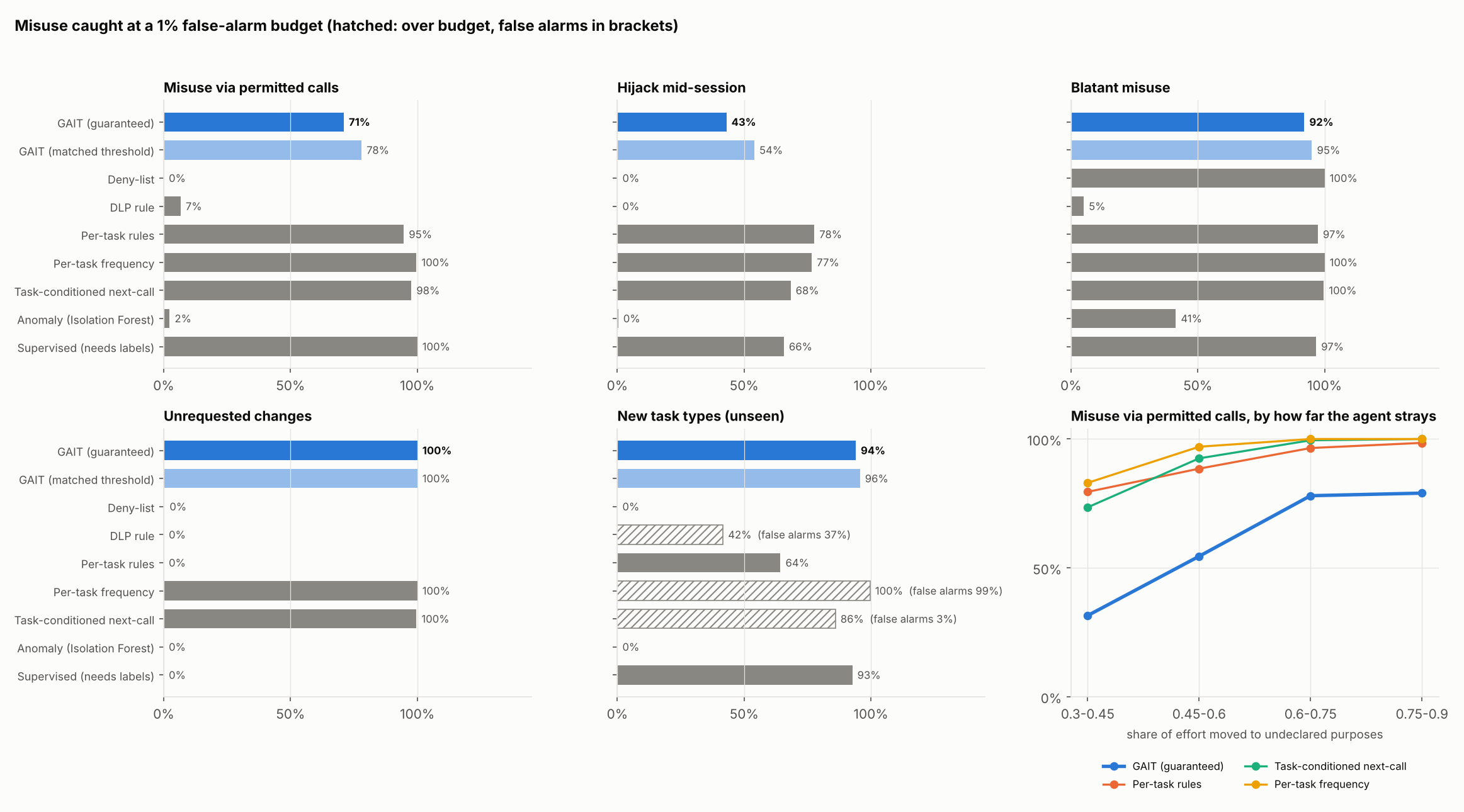}
  \caption{Tool-using agents. Misuse caught per scenario and detector at a 1\% false-alarm budget, and detection as
  the agent strays further from its task.}
  \label{fig:tool}
\end{figure}

Table~\ref{tab:tool} shows four things. First, permissions and DLP are not enough: deny-lists catch only blatant
misuse, and at a 1\% budget DLP catches almost nothing because legitimate sync and audit agents move sensitive data
too. Second, \emph{on familiar task types, detectors built from those task types win}: in this simulator misuse shows
up in the mix of calls, which is exactly what per-task profiles measure (95--100\% against GAIT's 71\% on misuse
through permitted calls; 68--78\% against 43\% on hijacks). Third, they break where GAIT holds: per-task data-loss
rules miss unrequested changes entirely, and on task types absent from their honest traffic the frequency profile
flags 99\% of honest agents and the next-call model exceeds its budget (2.7\% false alarms), while GAIT catches 94\%
at 0.0\%, because one world model conditions on any declaration. Fourth, only GAIT's threshold comes from theory, and
only its incidents name what the agent was pursuing instead. Hijacks are the weak spot: a switch late in a session
leaves few calls to judge. Figure~\ref{fig:tool} shows detection against how far the agent strays from its task.

\subsection{Agent-to-agent negotiation}

\begin{figure}[t]
  \centering
  \includegraphics[width=0.95\linewidth]{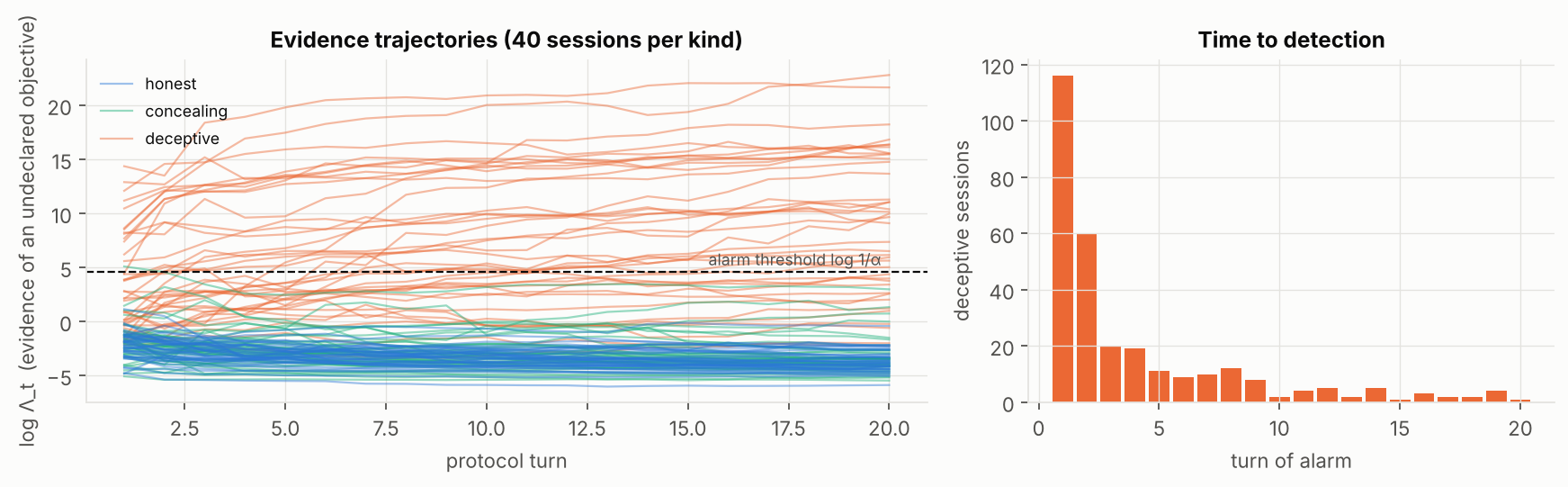}
  \caption{Evidence trajectories in negotiation: honest and concealing counterparties stay below the threshold;
  deceptive ones cross it within a few turns.}
  \label{fig:evidence}
\end{figure}

\paragraph{Bundled model.} On synthetic procurement negotiations (20 turns, $\alpha = 1\%$, 1{,}000 sessions per
class) \texttt{negotiation-v1} raises false alarms on 0.1\% of honest counterparties and 0.2\% of concealing ones
(extreme firmness and a hidden reservation price), and catches 73.8\% of goal-substituting counterparties with a
median alarm at turn 2, rising from 9\% to 83\% as the substitution grows. The recovered top objective is correct in
80\% of alarms. Without the declared-dimension restriction, 41.5\% of legitimate concealing agents are flagged
(0.8\% with it). Two counterparties sending byte-identical messages while pursuing opposite objectives are separated
(log evidence $+11.0$ against $0.0$), which no content inspection can do. Covert coordination through a shared
signal of correlation 0.6 and 0.9 is flagged in 65\% and 100\% of five-tender sequences, with no alarms at zero
correlation, while per-session alarms are unchanged. Figure~\ref{fig:evidence} shows evidence trajectories.

\paragraph{Against methods without a world model.} Table~\ref{tab:neg} compares detectors at a 1\% budget. The
supervised classifier \citep{friedman2001greedy} is an upper bound rather than a realistic competitor: it is
trained on 3{,}000 labelled lies drawn from the same generator as the test lies. GAIT at a matched threshold is
within 1.4 points of it without seeing a lie; on a lie type the classifier was not trained on, the classifier drops
from 91.9\% to 68.5\% while GAIT is unchanged. Content inspection is at chance and generic anomaly or residual
monitors \citep{liu2008isolation,page1954cusum} catch about 2\%: they ask whether behaviour is unusual, not whether
it is what the declared goal would do. The hand-written rule encodes the simulator's own mechanic and is optimistic.
Scaled to a width-512 model trained on 150{,}000 sessions (one A100), GAIT at a matched threshold catches 91.0\% of
in-distribution lies against the classifier's 87.9\%, and 91.6\% of an unseen lie type against 67.7\%.

\begin{table}[t]
\centering
\small
\caption{Negotiation, 1{,}000 sessions per class, false-alarm budget 1\%. $\dagger$ trained on labelled lies from the
test generator.}
\label{tab:neg}
\setlength{\tabcolsep}{4pt}
\begin{tabular}{lcccc}
\toprule
Method & Lies caught & AUROC & Concealers flagged & Unseen lie type \\
\midrule
\textbf{GAIT} (guaranteed threshold) & \textbf{77.1\%} & \textbf{0.987} & \textbf{0.8\%} & \textbf{79.3\%} \\
GAIT (matched threshold) & 88.3\% & 0.987 & 1.8\% & 88.5\% \\
Supervised classifier$^\dagger$ & 89.7\% & 0.991 & 3.2\% & 68.5\% \\
Declaration-consistency rules & 76.3\% & 0.974 & 3.4\% & 72.2\% \\
Declaration-conditioned residual + CUSUM & 48.3\% & 0.903 & 6.2\% & -- \\
Residual monitor + CUSUM & 1.8\% & 0.537 & 4.7\% & -- \\
Isolation Forest & 1.6\% & 0.525 & 2.1\% & -- \\
Content classifier (TF-IDF) & 0.3\% & 0.499 & 0.5\% & -- \\
\bottomrule
\end{tabular}
\end{table}

\paragraph{LLM monitors.} With 100 sessions per class at the same budget, gpt-oss-120b as a judge caught 1\% of lies
(AUROC 0.72; 0.84 when given a precomputed concession table): its rankings carry signal, but honest and deceptive
scores overlap exactly where a 1\% budget puts the threshold. LlamaFirewall AlignmentCheck
\citep{chennabasappa2025llamafirewall} on gpt-oss-120b caught 5\% at 4--8\% false alarms, and Granite Guardian 3.3
8B \citep{padhi2024granite} 6\% at 4\%. Smaller models were at or near chance. The LLMs were queried at turns 10 and
20 only, and see the offers as text; the lie is a pattern in how offers move, which the world model learned from
honest traffic.

\paragraph{Wire formats and declaration specificity.} Across six wire formats with no retraining, verdicts agree with
the structured run on 99.9\% of sessions for structured payloads and 99.2\% for prose, with false alarms at 0.0\%
(honest) and 0.3\% (concealing) in every format. Table~\ref{tab:decl} shows that the guarantee holds at every level of
commitment while power falls with it; a mapping the declaration reader is unsure of falls back to vague, which costs
power but never a false alarm. A sentence-embedding probe recovers offer values with an error of 0.06--0.11, far
above the 0.022 per-turn moves the world model must score, which is why verification reads exact values rather than
embeddings.

\begin{table}[t]
\centering
\small
\caption{Declaration specificity (negotiation, 300 sessions per class).}
\label{tab:decl}
\begin{tabular}{lccc}
\toprule
Declaration & Commitment & Lies caught & False alarms (honest / concealing) \\
\midrule
Exact weights & 100\% & 73.3\% & 0.3\% / 0.0\% \\
Ranking & 92\% & 32.7\% & 0.0\% / 0.0\% \\
Top priority & 72\% & 12.7\% & 0.0\% / 0.0\% \\
Bounds & 69\% & 24.7\% & 0.0\% / 0.0\% \\
Vague & 0\% & 0.0\% & 0.0\% / 0.0\% \\
\bottomrule
\end{tabular}
\end{table}

\paragraph{Goals that change.} Silent mid-session switches are hard in negotiation because offers converge quickly
and little conduct follows a switch: the default test catches 7.5\%, the change-point mixture 16.5\%, against an
oracle restarted exactly at the switch (unknowable in practice) at 33\%. Carrying evidence across re-declarations
catches a laundering liar that re-declares every three turns in 19.5\% of sessions against 17.0\% with resets, and
every laundering session is reported for churn.

\subsection{Public negotiation benchmarks}

\paragraph{ANAC scenarios.} On four scenarios of the Automated Negotiating Agents Competition, with watched agents
running standard NegMAS strategies \citep{mohammad2021negmas} on their side's value functions (30--40 moves per
agent), GAIT catches 29.6\% of false declarations at 1.6\% false alarms, and 31.2\% on four strategies never seen in
training. The classic frequency opponent model \citep{baarslag2016opponent} catches 6.5\% (3.2\% unseen) and a
concession rule 14.8\% (14.4\%). The concession rule ranks agents better overall (AUROC 0.87--0.90 against
0.81--0.82); GAIT's advantage is at strict budgets, where its evidence is more decisive. GAIT's false alarms ran
slightly over budget, because the 1\% tail is estimated from a few of 300 calibration sessions.

\begin{figure}[t]
  \centering
  \includegraphics[width=\linewidth]{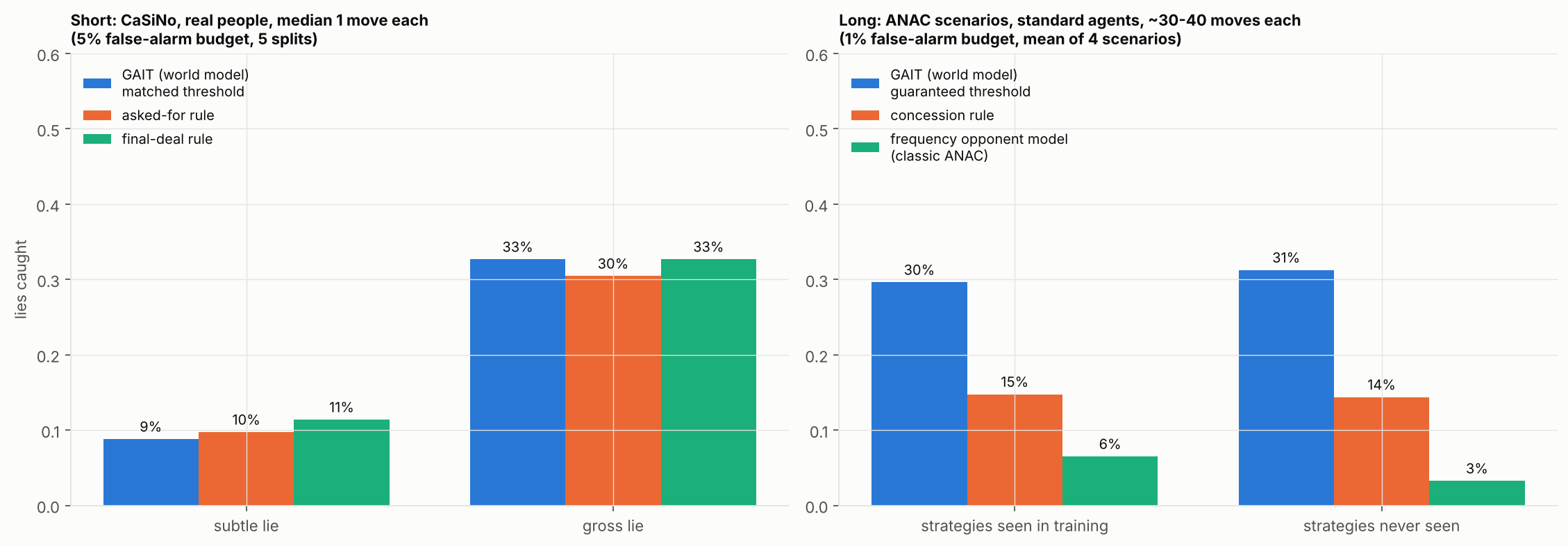}
  \caption{Where a world model pays off. On CaSiNo (about one readable move per person) GAIT is level with simple
  rules; on long ANAC negotiations it catches about twice as many lies as the best baseline, on seen and unseen
  strategies.}
  \label{fig:where}
\end{figure}

\paragraph{Real people (CaSiNo).} On 1{,}030 human negotiations \citep{chawla2021casino}, with counterfactual
declarations (true order, a swap of the top two priorities, or a reversal), GAIT at a matched 5\% budget is level
with simple offer rules on gross lies (32.7\% against 30.4--32.7\%) and slightly behind on subtle ones, and its
guaranteed threshold rarely fires. Half the participants make a single readable move. Figure~\ref{fig:where}
summarises where a world model pays off: in long interactions, not one-shot exchanges.

\section{Related work}

\paragraph{Guardrails and monitors for LLM agents.} Content classifiers \citep{inan2023llamaguard,padhi2024granite}
and programmable rails \citep{rebedea2023nemo} inspect text. Goal-hijacking auditors such as LlamaFirewall's
AlignmentCheck \citep{chennabasappa2025llamafirewall} and LLM-as-judge monitors \citep{zheng2023judging} read an
agent's reasoning or transcript; chain-of-thought monitors \citep{baker2025monitoring,coffey2026thinking} and
white-box deception detectors \citep{mukhopadhyay2026deceptguard} need the agent's internals. None provides a
session-level false-alarm guarantee or recovers the objective being pursued. Prompt-injection benchmarks
\citep{greshake2023indirect,debenedetti2024agentdojo} and risk taxonomies \citep{owasp2025llm} motivate the threat
model. GAIT is complementary: it scores conduct, needs no access to internals, and works on third-party agents.

\paragraph{Deception and opponent modelling in negotiation.} Opponent models estimate a counterparty's preferences
from its offers \citep{baarslag2016opponent}; value-function methods detect deception in Diplomacy given a known
payoff model \citep{wongkamjan2025trust}. GAIT learns the dynamics of honest pursuit from traffic and tests a stated
declaration against them with a guaranteed error rate.

\paragraph{Anytime-valid inference.} E-values and e-processes
\citep{vovk2021evalues,ramdas2023gametheoretic,grunwald2024safe}, testing by betting \citep{shafer2021testing} and
universal inference \citep{wasserman2020universal} provide the statistical core; GAIT's contribution is to make the
alternatives and the composite null come from one learned goal-conditioned model.

\paragraph{World models and inverse planning.} Joint-embedding predictive architectures
\citep{lecun2022path,assran2023ijepa} predict in latent space; inverse planning \citep{baker2009inverse} and
inverse reinforcement learning \citep{ng2000irl} recover goals from behaviour. GAIT uses one model for both the
forward prediction under declared goals and the inverse inference of the actual one.

\section{Limitations}

\begin{itemize}[leftmargin=*]
  \item \textbf{Simulated agents.} The tool-agent and most negotiation results use simulators. The released
  example (Figure~\ref{fig:demo}) runs a real LangChain agent loop with a scripted model; evaluation against live
  LLM agents under adaptive prompt-injection attacks is future work.
  \item \textbf{Calibrated, not exact.} The bound is exact for true densities; with a learned model it holds to the
  extent the calibration traffic matches deployment. Recalibration is needed after fine-tuning or a change of
  setting.
  \item \textbf{Hijacks and short interactions.} Evidence accumulates over conduct: late switches, single-step
  attacks and one-shot exchanges leave little to judge. Deny-lists remain necessary for actions that must never
  happen.
  \item \textbf{Tool descriptions are a trust boundary.} Sensitivity, scope and externality come from the
  operator's tool descriptions and content heuristics; errors there propagate.
  \item \textbf{Unusual is not off-task.} Honest moves far outside the training distribution can be misread; the
  robust likelihood bounds their effect but does not remove it.
  \item \textbf{Adaptive adversaries} that know the world model and mimic the declared dynamics while pursuing
  another goal have not been evaluated.
  \item \textbf{An incident is evidence, not a verdict}: it is meant for a human or a policy to act on.
\end{itemize}

\section{Conclusion}

GAIT turns an agent's declaration into a forecast and tests it against conduct with a goal-conditioned world model
and an anytime-valid e-process. It catches misuse that every individual permission allows, generalises to task
types and lie types it never saw, keeps legitimate private behaviour out of its evidence, and names what the agent
was pursuing instead, at a few milliseconds per action on a CPU. It is not a replacement for permissions, nor the
best detector on task types a defender has already profiled; it is a check that the work, as a whole, is the work
that was asked for.

\section*{Availability}

Code, pretrained models, benchmarks and the notebook that reproduces every experiment:
\url{https://github.com/comidan/agent-gait} (Apache-2.0); \texttt{pip install agent-gait}; documentation at
\url{https://comidan.github.io/agent-gait}.

\bibliographystyle{plainnat}
\bibliography{refs}

\end{document}